\documentclass[conference]{IEEEtran}
\IEEEoverridecommandlockouts

\usepackage{cite}
\usepackage{amsmath,amssymb,amsfonts}
\usepackage{algorithmic}
\usepackage{graphicx}
\usepackage{textcomp}
\usepackage{xcolor}
\usepackage[hidelinks]{hyperref}
\usepackage{float}
\usepackage[caption=false,font=footnotesize]{subfig}
\usepackage{placeins}
\usepackage{booktabs}
\usepackage{multirow}
\usepackage{graphicx}
\usepackage{makecell}

\def\BibTeX{{\rm B\kern-.05em{\sc i\kern-.025em b\kern-.08em
T\kern-.1667em\lower.7ex\hbox{E\kern-.1257emX}}}}

\begin{document}

\title{Efficient Histopathology Representation Learning for Spatial Gene Expression Prediction}

\author{
\IEEEauthorblockN{
Srihith Chennareddy, Alisa Yurovsky
}

\IEEEauthorblockA{
Department of Biomedical Informatics, Stony Brook University\\
Stony Brook, NY 11794, USA
}
}

\maketitle

\begin{abstract}

Spatial Transcriptomic (ST) enable spatially resolved molecular characterization of tissue but remain resource intensive compared to Hematoxylin and Eosin (H\&E)-stained histology. Predicting spatial gene expression directly from Whole Slide Images (WSIs) offers scalable alternative to molecular assays. However, existing models are computationally expensive and lack spatial context within the tumor microenvironment (TME). We propose ePathST, a lightweight model for Efficient Histopathology Representation Learning for Spatial Gene Expression Prediction. ePathST is a 3.39 million-parameter ConvNeXt V2-Atto student distilled from 1.1 billion-parameter H-Optimus-0 using patient-disjoint CPTAC WSIs across breast, colorectal, and kidney cancer cohorts. The distilled encoder is applied to paired H\&E histology--ST data from HEST-1K. We created a scale-aware PNA-based graph neural network (GNN) that integrates local, mesoscopic, and macroscopic tissue context to predict spatial gene expression beyond patch-level morphology. Across HEST-1K, ePathST achives an average Pearson correlation coefficient (PCC) of 0.3687, retaining almost 94\% performance of billion-parameter state of the art pathology foundation models (PFMs) with 215$\times$ smaller parameter size and 533$\times$ less compute per WSI. Further, ePathST achieves a new compute--performance Pareto frontier. External evaluation on independent TCGA cohorts, comprising over 31 million tissue patches, demonstrated significant positive molecular correlations across the HVG50 genes, including CD3E in BRCA ($\rho = 0.47$). Combined clinical and ePathST predicted gene expression risk scores were associated with COAD progression and KIRC mortality, providing spatial molecular features for prognostic modeling in precision oncology. Overall, ePathST provides an efficient and scalable model for gene expression prediction from routine histology with significantly fewer computational resources.

\end{abstract}


\section{Introduction}

Cancer remains a major global health burden with 20.6 million new cases each year and is a leading cause of mortality worldwide with over 9.8 million deaths~\cite{bib1}. Effective treatment remains challenging as tumors are spatially heterogeneous, characterized by malignant, immune and stromal populations organized into distinct tissue regions and microenvironments~\cite{bib2}. Hematoxylin and Eosin (H\&E)-stained histology remains essential for cancer diagnosis and patient prognosis~\cite{bib3}. Pathologists rely primarily on visual examination of tissue architecture and cellular morphology to analyze the tumor microenvironment (TME), limiting quantitative analysis across large tissue regions \cite{bib4}. With the increasing adoption of digital pathology, H\&E-stained slides can be represented as gigapixel whole-slide images (WSIs), enabling accurate large-scale computational analysis across spatial scales \cite{bib5,bib6}.

Histology offers insights into the molecular tumor state, such as gene expression, through morphology, cell organization and spatial interactions~\cite{bib7}. Traditional transcriptomic methods include bulk RNA-seq which averages expression across tissue, and scRNA-seq which resolves individual cells but both lose their spatial location~\cite{bib8}. While predicting traditional transcriptomics from routine histology has been extensively studied and established, mapping high-resolution Spatial Transcriptomics (ST) remains a challenge. Spatial transcriptomics is an emerging technology that preserves both gene-expression measurements and the spatial location of each measurement tissue locations~\cite{bib9}. ST integrated with WSI Histology enables molecular heterogeneity, revealing spatial tumor states, immune and stromal niches, and localized molecular programs not captured by traditional bulk transcriptomics~\cite{bib10}. However, ST remains substantially resource-intensive and rarely available compared to conventional H\&E histology~\cite{bib11,bib12}. Predicting spatial gene expression directly from H\&E therefore offers potential to expand spatial molecular characterization to tissue collections for which paired spatial transcriptomic measurements are unavailable~\cite{bib13}.

Recent advances in large-scale pathology representation learning have substantially improved the ability of computational models to extract biologically informative features from H\&E images~\cite{bib14}. This provides a cost effective alternative, developing models for spatial transcriptomic extraction using routine histology. Nevertheless, existing pathology models are limited in their use for spatial transcriptomic prediction. First, increasingly large pathology foundation models require substantial computational resources~\cite{bib15}, limiting their accessibility to pathology labs without dedicated compute clusters. Second, patch-based approaches typically represent each location using a restricted local field of view, whereas tumor-associated molecular states may depend on tissue organization extending across larger physical scales beyond patches. Together, these challenges motivate models that are both computationally efficient and capable of incorporating broader spatial context~\cite{bib16,bib17}.

To address these challenges, we introduce ePathST, an efficient
framework for histopathology representation learning and spatial
gene expression prediction. ePathST distills representations from
H-Optimus-0 into a 3.39-million-parameter ConvNeXt V2-Atto encoder.
A scale-aware PNA graph network integrates local, mesoscopic,
and macroscopic tissue context through learned fusion.
The graph network predicts residual corrections to patch-level
expression estimates, combining local morphology with information
about surrounding tissue architecture.

The primary contributions of this work are:
1) Compact pathology encoder distilled from a billion-parameter
foundation model for efficient spatial gene expression prediction;
2) Scale-aware multiscale PNA framework that integrates
tissue morphology and organization across physically defined tissue neighborhoods;
3) Evaluation on HEST-1K  benchmark across three cancer cohorts, for
spatial gene expression prediction accuracy, spatial molecular domain recovery,
computational efficiency, and spatial-context ablations; and
4) Independent TCGA evaluation of molecular concordance and downstream survival prediction across predicted spatial gene expression, bulk RNA, and clinical variables

\begin{figure*}[!t]
    \centering
    \setlength{\fboxsep}{0pt}
    \fbox{%
        \includegraphics[
            width=\dimexpr\textwidth-2\fboxrule\relax,
            trim=0cm 0cm 0cm 0cm,
            clip
        ]{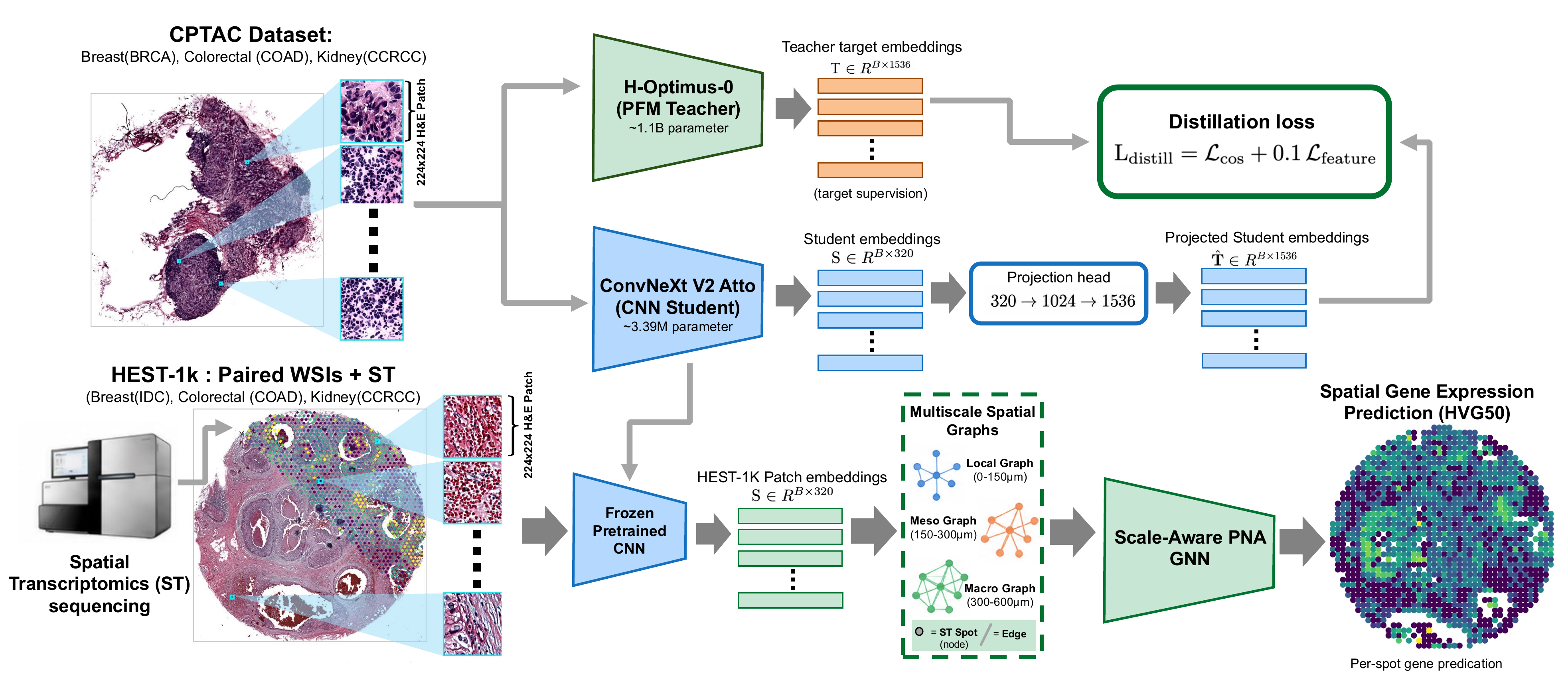}%
    }
    \caption{Overview of the ePathST framework. A compact histopathology encoder is first distilled from the H-Optimus-0 teacher using CPTAC H\&E patches. The frozen student encoder is then applied to HEST-1K patches, whose representations are integrated using scale-aware multiscale spatial graphs for spot-level gene-expression prediction.}
    \label{fig:architecture}
\end{figure*}

\section{Related Work}

\subsection{Computational Pathology Representation Learning}

Deep learning has shifted computational pathology from
task-specific supervised models toward general-purpose representations
learned from large-scale histopathology datasets. Early work demonstrated that
convolutional neural networks could learn clinically and molecularly relevant
features directly from H\&E images. Coudray et al. used a supervised
CNN to classify lung cancer subtypes and predict recurrent genomic mutations
from whole-slide histology~\cite{bib18}. Subsequent work reduced the
dependence on dense expert annotations through weakly supervised learning.
Campanella demonstrated clinical-scale cancer classification
from WSIs using only slide-level labels, establishing multiple-instance
learning as an effective paradigm for gigapixel pathology~\cite{bib19}.

The field subsequently moved toward self-supervised pretraining, where
representations are learned from unlabeled histology before adaptation to
downstream tasks. CTransPath combined convolutional and Transformer
architectures with contrastive pretraining to learn transferable
histopathology representations~\cite{bib20}. More recent pathology foundation models have extended this paradigm through substantially larger and more diverse pretraining datasets. A general purpose pathology foundation model, UNI, was pretrained using 100,000 WSIs (77TB of data) across 20 major tissue types and could transfer across 34 unique computational pathology tasks~\cite{bib21}. Virchow was further scaled by pretraining on 1.5 million H\&E-stained whole-slide images and demonstrated strong transfer across cancer detection and biomarker prediction tasks~\cite{bib22}.  More recently, TITAN extended foundation-model pretraining to multimodal whole-slide representation learning combining 335,645 WSIs together with 182,862 pathology reports and 423,122 synthetic captions~\cite{bib23}. PathOrchestra, trained on 287,424 slides from 21 tissue types, demonstrated the clinical readiness of large-scale self-supervised PFMs by achieving over 0.95 accuracy across 47 tasks~\cite{bib24}. GenBio-PathFM, a 1.1 billion parameter encoder achieved state-of-the-art performance across public pathology benchmarks, including HEST for spatial gene-expression prediction while using public training data~\cite{bib25}. 

\subsection{Histology-Based Spatial Transcriptomic Prediction}

The availability of paired histology and spatial transcriptomic data has enabled models that infer local gene expression directly from WSIs. ST-Net established the feasibility of the task by predicting
spatial gene expression patterns from breast cancer H\&E images using
convolutional features~\cite{bib26}. Hist2ST extended this formulation
by combining convolutional image encoding with Transformer and graph neural
network modules to capture global and neighboring tissue context
~\cite{bib27}. TRIPLEX is a novel deep learning framework that used spot morphology, local tissue context, and global WSI to improve spatial gene expression prediction~\cite{bib28}. These studies established that histological morphology
contains predictive information about spatially resolved molecular states.

Comparisons across early methods were complicated by differences in tissue types, gene panels, preprocessing, and evaluation protocols. HEST-1k addressed this limitation by assembling paired histology and spatial transcriptomic data at a substantially larger scale and introducing HEST-Benchmark~\cite{bib29}. The benchmark evaluates frozen image representations under a standardized downstream prediction protocol, enabling direct comparison of image encoders and PFMs.

\subsection{Spatially Contextual Pathology Models}
Graph-based approaches have been developed to incorporate
spatial context beyond individual image patches to enhance ST prediction. Song et al. used an Adaptive spatial GNN to improve spatial gene expression prediction by focusing on most informative tissue~\cite{bib30}. MERGE introduced a hierarchical graph with inter-cluster connections between neighborhood and tissue regions~\cite{bib31}. GR2ST combines physical proximity and functional graph connecting spots to capture local tissue structure and spatial neighborhoods~\cite{bib32}. STAG uses a dual branch hyper graph framework capturing higher order relationships between tissue spot groups~\cite{bib33}.

However, improved performance from spatial message passing does not by itself establish whether authentic physical tissue topology provides the predictive signal. Additional model capacity, regularization, or generic neighborhood aggregation may yield similar improvements.


\section{Methodology}
As illustrated in Fig.~\ref{fig:architecture}, our model ePathST uses H\&E histology patches extracted from CPTAC WSIs across breast, colorectal, and kidney cancers. We used the state of the art pathology foundation model (PFM), H-Optimus-0~\cite{hoptimus0}, as the teacher and ConvNeXt V2-Atto, a lightweight CNN, as our student model, which we fully trained for pathology representation learning. H-Optimus-0 provides target embeddings as ground truth to train the CNN student, using a distillation cosine and feature loss function to capture tissue morphology. We then apply the frozen CNN to HEST-1k to extract morphology embeddings from spot centered HEST-1k H\&E patches. These morphology embeddings are combined with a scale-aware, multiscale Principal Neighborhood Aggregation (PNA) graph neural network (GNN) to incorporate spatial context and tissue organization within the TME. Finally, the combined CNN--GNN framework is used to predict spatial gene expression across the HEST-1K 50-gene benchmark panel.

\subsection{Data Cohorts and Preprocessing}

Our corpus includes over 953,000 H\&E image patches for pretraining, downstream fine-tuning, spatial gene expression evaluation from CPTAC and HEST-1k, with 31,054,677 additional patches from TCGA for independent molecular and prognostic evaluation, across three cancers. The Clinical Proteomic Tumor Analysis Consortium (CPTAC) provides H\&E images for pathology representation distillation. The HEST-1K dataset provides paired H\&E histology and spatial transcriptomics (ST) for downstream spatial gene-expression prediction. The Cancer Genome Atlas (TCGA) provides independent H\&E images, measured bulk RNA expression, and clinical outcomes for molecular validation and survival analysis. The three datasets encompass nine cancer-specific cohorts spanning breast, colorectal, and kidney cancers.

{CPTAC:} Using the Imaging Data Commons, we acquired H\&E whole-slide images (WSIs) from the CPTAC-BRCA, CPTAC-COAD, and CPTAC-ccRCC cohorts. After applying quality-control criteria based on specimen type, tissue composition, and physical resolution to 598 candidate slides, we retained 363 distinct WSIs from 363 unique patients with 106 BRCA, 47 COAD, and 210 ccRCC as shown in Table~\ref{tab:cptac_dataset}. Prior to patch extraction, we divided WSIs into 80/10/10 training, validation, and test sets using random sampling. In order to get 564,312 H\&E patches for pathological representation distillation, tissue sections were sampled as $224 \times 224$ pixel patches at a resolution of about $0.5~\mu\mathrm{m/pixel}$.

\begin{table}[!htbp]
\centering
\caption{CPTAC cohort used for pathology representation distillation.}
\label{tab:cptac_dataset}
\begin{tabular}{lrrr}
\hline
\textbf{Cohort} & \textbf{WSIs} & \textbf{Patients} & \textbf{H\&E Patches} \\
\hline
CPTAC-BRCA  & 106 & 106 & 167,825 \\
CPTAC-COAD  & 47  & 47  & 80,776  \\
CPTAC-ccRCC & 210 & 210 & 315,711 \\
\hline
\textbf{Total} & \textbf{363} & \textbf{363} & \textbf{564,312} \\
\hline
\end{tabular}
\end{table}

\FloatBarrier

{HEST-1K:} We utilized paired WSI and ST data from HEST-1K for spatial gene expression prediction. In Table~\ref{tab:hest_dataset}, the dataset comprised of 202 distinct WSIs from 68 patients, with 120 WSIs breast invasive ductal carcinoma (IDC), 58 WSIs colorectal adenocarcinoma (COAD), and 24 WSIs clear-cell renal cell carcinoma (ccRCC). We verified ST coordinates alignment before extracting a $224 \times 224$ pixel H\&E patch surrounding each transcriptomic spot location. This generated 389,621 aligned spot-patch pairs, comprising 129,188 for IDC, 186,213 for COAD, and 74,220 for ccRCC. For multiscale GNN training, we utilized 117 IDC, 54 COAD, and 20 ccRCC WSIs. Separately, the official HEST-1K benchmark used four IDC, two COAD, and six ccRCC folds, with representative training/testing splits of 4/1, 3/1, and 20/4 WSIs, respectively, using the corresponding 50 highly variable genes.

\begin{table}[!t]
\centering
\caption{HEST-1K cohorts and evaluation splits for spatial gene-expression prediction.}
\label{tab:hest_dataset}
\setlength{\tabcolsep}{3pt}
\renewcommand{\arraystretch}{1.2}

\resizebox{\columnwidth}{!}{%
\begin{tabular}{lccccccc}
\hline
\textbf{Cancer} &
\textbf{Patients} &
\textbf{WSIs} &
\textbf{Spots/Patches} &
\shortstack{\textbf{Train (GNN)}\\\textbf{WSIs / Spots}} &
\textbf{Folds} &
\shortstack{\textbf{Official Train}\\\textbf{WSIs / Spots}} &
\shortstack{\textbf{Official Test}\\\textbf{WSIs / Spots}} \\
\hline

IDC & 36 & 120 & 129,188 &
117 / 109,294 &
4 &
3 / 32,531 &
1 / 3,005 \\

COAD & 8 & 58 & 186,213 &
54 / 167,185 &
2 &
3 / 10,572 &
1 / 5,079 \\

ccRCC & 24 & 24 & 74,220 &
20 / 55,849--67,651 &
6 &
20 / 67,651 &
4 / 6,569 \\

\hline
\textbf{Total} &
\textbf{68} &
\textbf{202} &
\textbf{389,621} &
\textbf{191 / 332,328--344,130} &
-- & -- & -- \\
\hline
\end{tabular}%
}
\end{table}

{TCGA:} The Cancer Genome Atlas (TCGA) contains raw H\&E WSIs, matched bulk RNA-sequencing measurements, and clinical outcomes that we used for independent molecular validation and survival analysis~\cite{bib35}. We screened 1,962 patients and applied quality-control criteria, retaining 1,931 WSIs from 1,931 patients across three cancer cohorts: 1,030 breast carcinoma (BRCA), 413 colon adenocarcinoma (COAD), and 488 kidney renal clear-cell carcinoma (KIRC), as shown in Table~\ref{tab:tcga_dataset}. For downstream inference, we generated tissue pseudo-spots on a 100-$\mu$m hexagonal grid, producing 31,054,677 H\&E patches centered on spots. Survival analysis included 1,861 eligible patients with 393 events. Progression-free interval (PFI) was evaluated for BRCA and COAD, and overall survival (OS) for KIRC~\cite{bib36}, with median follow-up periods of 2.61, 2.17, and 4.61 years, respectively. 

\begin{table}[!t]
\centering
\caption{TCGA cohorts used for independent molecular validation and prognostic evaluation.}
\label{tab:tcga_dataset}

\setlength{\tabcolsep}{3pt}
\renewcommand{\arraystretch}{1.25}

\resizebox{\columnwidth}{!}{%
\begin{tabular}{ccccccccc}
\hline

\textbf{Cancer} &
\shortstack[c]{\textbf{Screened}\\\textbf{Patients}} &
\shortstack[c]{\textbf{Retained}\\\textbf{WSIs}} &
\shortstack[c]{\textbf{Tissue}\\\textbf{Pseudo-spots}} &
\shortstack[c]{\textbf{H\&E}\\\textbf{Patches}} &
\shortstack[c]{\textbf{Survival}\\\textbf{Cohort}} &
\textbf{Events} &
\textbf{Endpoint} &
\shortstack[c]{\textbf{Median Follow-up}\\\textbf{(Years)}} \\

\hline

TCGA-BRCA & 1,045 & 1,030 & 15,624,980 &
15,624,980 & 994 & 130 & PFI & 2.61 \\

TCGA-COAD & 429 & 413 & 5,401,047 &
5,401,047 & 384 & 101 & PFI & 2.17 \\

TCGA-KIRC & 488 & 488 & 10,028,650 &
10,028,650 & 483 & 162 & OS & 4.61 \\

\hline

\textbf{Total} &
\textbf{1,962} &
\textbf{1,931} &
\textbf{31,054,677} &
\textbf{31,054,677} &
\textbf{1,861} &
\textbf{393} &
-- & -- \\

\hline
\end{tabular}%
}
\end{table}

\subsection{Pathology Representation Distillation}
To obtain a compact pathology representation as shown in Fig.~\ref{fig:architecture} while preserving knowledge from a large pathology foundation model, we distilled the frozen H-Optimus-0~\cite{hoptimus0} teacher into an ImageNet-initialized ConvNeXt V2-Atto student using the patient-disjoint CPTAC H\&E histology partitions. For an input patch $x_i$, the teacher and student produced
\begin{equation}
\mathbf{t}_i=f_T(x_i)\in\mathbb{R}^{1536},
\qquad
\mathbf{h}_i=f_S(x_i)\in\mathbb{R}^{320},
\end{equation}

where $f_T$ denotes the 1.133 billion-parameter H-Optimus-0 teacher and $f_S$ the 3.39 million-parameter ConvNeXt V2-Atto student.

As embedding dimensions differed, a training-only projection head mapped the student representation into the teacher feature space,
\begin{equation}
\mathbf{s}_i=p(\mathbf{h}_i),
\qquad
320\rightarrow1024\rightarrow1536,
\end{equation}

with a GELU nonlinearity between linear layers. Teacher and projected student embeddings were independently $\ell_2$-normalized before loss computation. Distillation minimized

\begin{equation}
\mathcal{L}_{\mathrm{distill}}
=
\mathcal{L}_{\mathrm{cos}}
+
0.1\,\mathcal{L}_{\mathrm{feature}}
\end{equation}

where $\mathcal{L}_{\mathrm{feature}}$ is Smooth-L1 loss between the normalized teacher and projected student embeddings, and

\begin{equation}
\mathcal{L}_{\mathrm{cos}}
=
\frac{1}{B}
\sum_{i=1}^{B}
\left(
1-\bar{\mathbf{t}}_i^{\top}\bar{\mathbf{s}}_i
\right),
\end{equation}

with $B$ denoting the minibatch size. The selected checkpoint at epoch 55 achieved a mean teacher--student cosine similarity of 0.9060 on the CPTAC test dataset.

The student and projection head were optimized using AdamW with learning rates of $1\times10^{-4}$ and $3\times10^{-4}$, respectively, weight decay of $0.05$, and batch size 256. Training used cosine learning-rate decay with a three-epoch warm-up for up to 100 epochs, with checkpoint selection based on validation teacher--student cosine similarity. After distillation, the projection head was discarded and the frozen 320-dimensional student encoder was used for all downstream HEST-1K experiments.

\begin{table*}[t]
\centering
\caption{Comparison with pathology foundation models on the HEST-1K spatial
gene expression benchmark. PCC is reported for IDC, COAD, and ccRCC, with
the average calculated across the three cancer cohorts. Relative model size
is normalized to the full ePathST model (5.25M parameters).}
\label{tab:hest_benchmark}

\resizebox{\textwidth}{!}{
\begin{tabular}{llcccccc}
\toprule

\multirow{2}{*}{\textbf{\makecell[c]{Method}}} &
\multirow{2}{*}{\textbf{\makecell[c]{Architecture}}} &
\multirow{2}{*}{\textbf{\makecell[c]{Parameters\\(Millions)}}} &
\multirow{2}{*}{\textbf{\makecell[c]{Relative\\Size}}} &
\multicolumn{4}{c}{\textbf{HEST-1K PCC $\uparrow$}} \\

\cmidrule(lr){5-8}

&
&
&
&
\textbf{IDC} &
\textbf{COAD} &
\textbf{ccRCC} &
\textbf{Average} \\

\midrule

GigaPath
& ViT-G/14
& 1135
& 216.19$\times$
& 0.5515
& 0.2992
& 0.2430
& 0.3646 \\

H-Optimus-0
& ViT-g/14
& 1134
& 216.00$\times$
& \textbf{0.5976}
& 0.3086
& 0.2676
& 0.3913 \\

GenBio-PathFM
& ViT-G
& 1133
& 215.94$\times$
& 0.5872
& 0.3284
& 0.2615
& \textbf{0.3924} \\

UNI2-h
& ViT-H/14
& 681
& 129.71$\times$
& 0.5898
& 0.3015
& 0.2640
& 0.3851 \\

Virchow2
& ViT-H/14
& 632
& 120.38$\times$
& 0.5971
& 0.2581
& \textbf{0.2719}
& 0.3757 \\

CONCH v1.5
& ViT-L/16
& 307
& 58.48$\times$
& 0.5440
& 0.2802
& 0.2176
& 0.3473 \\

Kaiko ViT-B/16
& ViT-B/16
& 86
& 16.38$\times$
& 0.5352
& 0.2812
& 0.2291
& 0.3485 \\

CTransPath
& Swin-Tiny
& 27.5
& 5.24$\times$
& 0.4993
& 0.2382
& 0.2362
& 0.3246 \\

ResNet50
& ResNet-50 CNN
& 25.5
& 4.86$\times$
& 0.4739
& 0.2500
& 0.2252
& 0.3164 \\

\midrule

\textbf{ePathST-E}
& \textbf{Frozen CNN}
& \textbf{3.39}
& \textbf{0.65$\times$}
& 0.4890
& 0.3151
& 0.2275
& 0.3438 \\

\textbf{ePathST}
& \textbf{\makecell[l]{Frozen CNN + GNN}}
& \textbf{5.25}
& \textbf{1.00$\times$}
& 0.5384
& \textbf{0.3302}
& 0.2375
& 0.3687 \\

\bottomrule
\end{tabular}
}

\vspace{1mm}
\begin{flushleft}
\footnotesize
\end{flushleft}

\end{table*}

\subsection{Multiscale Spatial Gene-Expression Prediction}

Following distillation, the frozen ePathST encoder was transferred to HEST-1K for spatial gene-expression prediction. Each transcriptomic spot $i$ was associated with a $224\times224$ H\&E patch centered at its spatial coordinate and encoded as

\begin{equation}
\mathbf{h}_i=f_S(x_i)
\in\mathbb{R}^{320}.
\end{equation}

Spatial coordinates were not included in the node feature vector and were used only to define physical graph connectivity. A nonlinear patch-level predictor first estimated expression using only the morphology of the target patch,

\begin{equation}
\hat{\mathbf{y}}_{\mathrm{patch},i}
=
f_{\mathrm{patch}}(\mathbf{h}_i).
\end{equation}

where $f_{\mathrm{patch}}$ maps the 320-dimensional representation through 128- and 64-dimensional hidden layers with LayerNorm, GELU, and dropout before the gene-expression output.

To incorporate tissue context beyond the target patch, transcriptomic spots
were treated as graph nodes and connected according to their physical WSI
coordinates. We evaluated candidate neighborhood radii

\begin{equation}
\mathcal{R}
=
\{50,100,150,200,300,400,500,600\}\,\mu\mathrm{m}.
\end{equation}

Let $V$ denote the set of transcriptomic spots, $d_{ij}$ the physical distance between spots $i$ and $j$, and $E_L$, $E_M$, and $E_G$ the local, mesoscopic, and macroscopic edge sets, respectively. Three non-overlapping spatial scales were constructed within each tissue section as

\begin{equation}
\begin{aligned}
E_L &=
\{(i,j)\in V\times V : 0<d_{ij}\leq150\,\mu\mathrm{m}\},\\
E_M &=
\{(i,j)\in V\times V : 150<d_{ij}\leq300\,\mu\mathrm{m}\},\\
E_G &=
\{(i,j)\in V\times V : 300<d_{ij}\leq600\,\mu\mathrm{m}\}.
\end{aligned}
\end{equation}

The corresponding graphs,
$\mathcal{G}_L=(V,E_L)$,
$\mathcal{G}_M=(V,E_M)$, and
$\mathcal{G}_G=(V,E_G)$,
retained at most 8, 12, and 16 nearest eligible neighbors per node,
respectively. Edge distances were normalized and encoded using 16
radial-basis-function (RBF) features.

Each scale was processed by an independent two-layer Principal Neighborhood
Aggregation (PNA) branch with hidden dimension 128. PNA used mean, maximum,
minimum, and standard-deviation aggregators together with identity,
amplification, and attenuation degree scalers. Let

\begin{equation}
\mathbf{H}
=
[\mathbf{h}_1,\ldots,\mathbf{h}_{|V|}]^{\top}
\in\mathbb{R}^{|V|\times320}.
\end{equation}

denote the node-feature matrix. Each branch produced a 64-dimensional
contextual representation,

\begin{equation}
\begin{aligned}
\mathbf{Z}^{s}
&= \operatorname{PNA}_{s}
\left(\mathbf{H},\mathcal{G}_{s},\boldsymbol{\Phi}_{s}\right)
\in \mathbb{R}^{|V|\times64},\\
\mathbf{z}_{i}^{s}
&= [\mathbf{Z}^{s}]_{i},
\qquad s\in\{L,M,G\}.
\end{aligned}
\end{equation}

where $\boldsymbol{\Phi}_{s}$ denotes the 16-dimensional RBF-encoded edge
features for graph $\mathcal{G}_{s}$. A learned softmax gate combined the
original patch representation with the local, mesoscopic, and macroscopic
contextual representations, enabling the contribution of each spatial scale
to vary across tissue locations.
Rather than replacing the patch prediction, the graph network predicted a residual correction,

\begin{equation}
\Delta\hat{\mathbf{y}}_{\mathrm{graph},i}
=
\left[
f_{\mathrm{graph}}
\left(
\mathbf{H},
\{\mathcal{G}_{s},\boldsymbol{\Phi}_{s}\}_{s\in\{L,M,G\}}
\right)
\right]_{i},
\end{equation}

yielding the final prediction

\begin{equation}
\boxed{
\hat{\mathbf{y}}_i
=
\hat{\mathbf{y}}_{\mathrm{patch},i}
+
\Delta\hat{\mathbf{y}}_{\mathrm{graph},i}
}.
\end{equation}

During graph training, the patch predictor was frozen and the final graph-correction layer was zero-initialized so that optimization began from the patch-only solution.

\begin{figure*}[t]
    \centering
    \includegraphics[width=\textwidth]{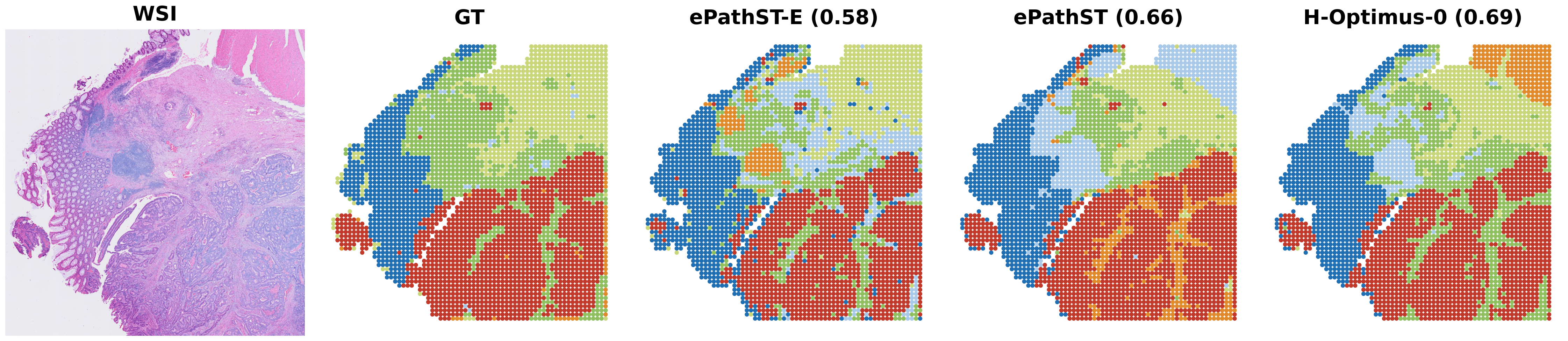}
    \vspace{-10pt}
    \caption{Leiden clustering comparison of spatial molecular domains for a representative HEST-1K sample. Ground-truth clusters are compared with clusters derived from predicted gene-expression profiles from ePathST-E, ePathST, and H-Optimus-0.}
    \label{fig:leiden_comparison}
\end{figure*}

\subsection{Independent Molecular Validation and Prognostic Evaluation}

We applied frozen ePathST-E, ePathST and H-Optimus-0 from HEST-1K to TCGA to predict HVG50 spatial gene across cancers. We averaged predictions across three IDC, two COAD, and six ccRCC fold models. Models were trained with seed 0, across tissue spots for each patient. Predictions were inverse-normalized using training statistics for every fold to recover original expression scale. Bulk RNA expression, was transformed as $\log_2(\mathrm{TPM}+1)$. Molecular concordance between bulk RNA and predicted spatial gene expression was evaluated using Spearman correlation across 2000 patient-level bootstrap resamples. We applied Benjamini--Hochberg correction across 150 gene--cancer pairs per model ($q<0.05$). We adjusted correlations for tumor purity and characterized transcript specificity through matched-gene analyses.

Age and cancer stage were combined with predicted spatial gene expression, bulk RNA, or image embeddings for prognostic evaluation. Predicted gene expression was combined with bulk expression and tested against the clinical baseline. Clinical-only models used a small ridge penalty, while elastic-net Cox models used an \(\ell_1\) ratio of 0.5 with clinical variables unpenalized. We derived regularization strength using Harrell’s concordance index in five-fold cross-validation within each outer training set. Image embeddings were standardized and reduced to 32 principal components, with preprocessing fitted on the training data.

Uno’s concordance index was evaluated at 5 years for BRCA and KIRC and 3 years for COAD. We compared ePathST predicted gene expression for additional improvement in survival prediction beyond clinical variables in BRCA. Paired differences were tested using corrected resampled \(t\)-tests, with Benjamini–Hochberg adjustment for secondary comparisons. Cox models adjusted for age and cancer stage evaluated associations between combined clinical and ePathST risk scores and outcomes. Sensitivity analyses examined aggregation, sampling density, and clinical covariates, while post hoc permutation controls assessed molecular concordance and KIRC prognosis.

\section{Results}

All evaluation used patient-disjoint partitions to prevent samples from the same patient from appearing across training and evaluation sets. Representation quality was first evaluated using the official HEST-1K frozen-encoder protocol. The patch embeddings were reduced to 256 dimensions using PCA and evaluated with Ridge regression on official HEST-1k highly variable 50 genes (HVG50) set. Pearson correlation coefficient (PCC) was used as the primary metric and was computed for each gene on held-out samples before averaging across genes within each cancer cohort.

The full ePathST prediction system and ablation models were evaluated on NVIDIA H200 GPUs  using identical patient-level partitions and gene targets to ensure direct comparability. Model selection was performed exclusively on validation data, with the held-out test partitions used only for final evaluation. Efficiency was characterized using deployed parameter counts and encoder TFLOPs measured for a single $224\times224$ H\&E patch under an identical protocol for student, teacher and PFM models.

\begin{figure*}[t]
    \centering
    \includegraphics[
        width=\textwidth,
        trim=0 0 0 0,
        clip
    ]{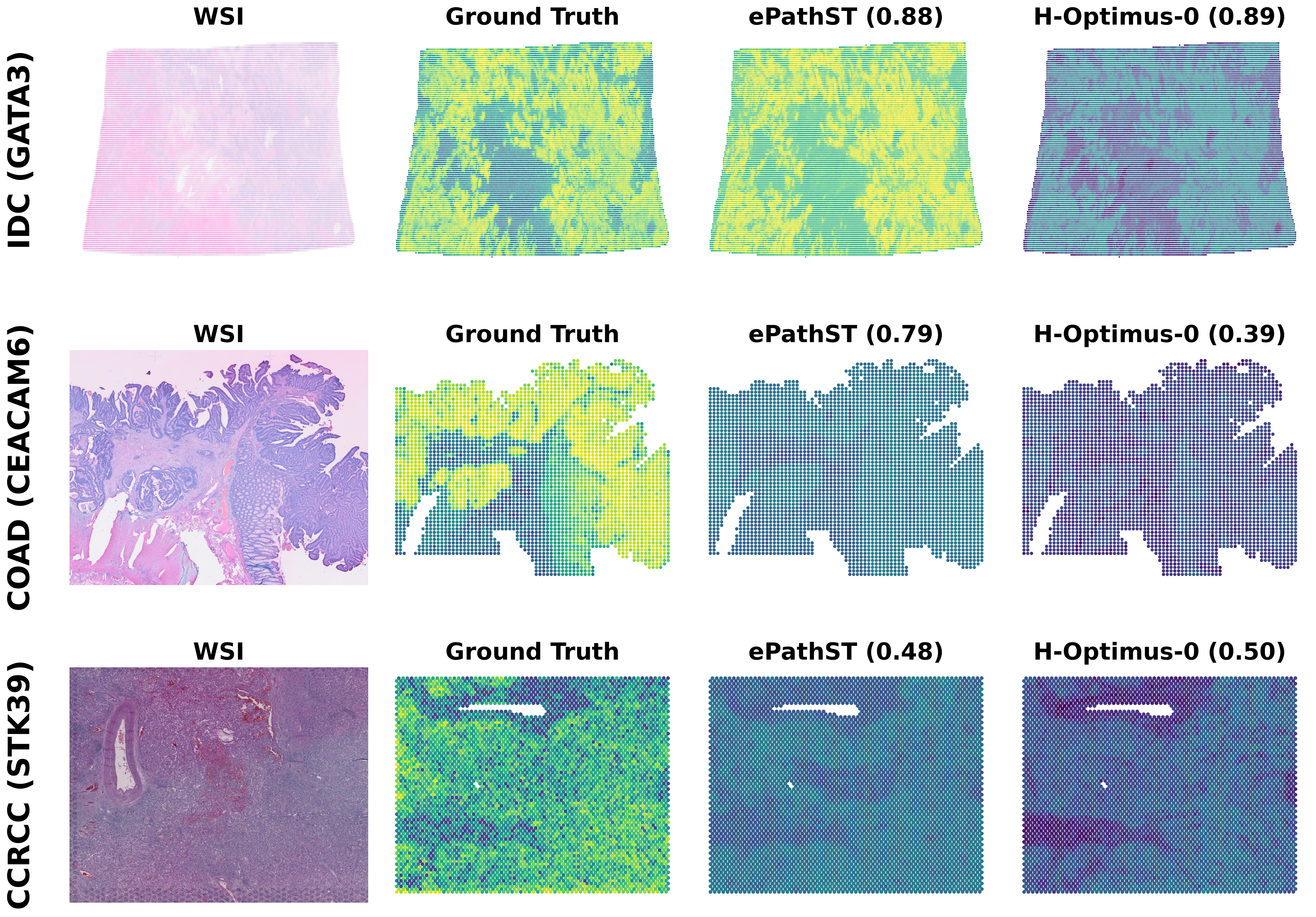}
    \vspace{-10pt}
    \caption{Representative spatial gene expression predictions across IDC, COAD, and ccRCC. Ground-truth expression maps are compared with predictions from ePathST and H-Optimus-0, with Pearson correlation coefficients.}
    \label{fig:gene_expression_maps}
\end{figure*}

\subsection{Spatial Gene Expression Prediction}

We evaluated ePathST on the HEST-1K spatial gene expression benchmark across breast cancer invasive ductal carcinoma (IDC), colorectal adenocarcinoma (COAD), and kidney cancer clear-cell renal cell carcinoma (ccRCC). Performance was measured using the Pearson correlation coefficient (PCC) between predicted and measured spatial gene expression across the three cancer cohorts.

ePathST is a small light weight 5.25 million parameters model which achieved competitive gene expression of 0.5384 on IDC, 0.3302 on COAD, 0.2375 on ccRCC and an average of 0.3687. Compared to SOTA large frontier pathology foundation models such as H-Optimus-0 and GenBio-PathFM which are over 1.1 billion parameters, ePathST captured almost 94\% prediction performance of pathology foundation models while being over 215x smaller as shown in Table~\ref{tab:hest_benchmark}.  Further, ePathST is the best model for colorectal cancer(COAD), outperforming existing large pathology models.  

These results show that a compact pathology representation preserves molecularly relevant information from H\&E images. ePathST-E, the encoder-only model, captures local morphological features associated with gene expression. ePathST improves prediction by integrating multiscale tissue context through the PNA GNN. This improvement demonstrates the additional predictive value of tissue morphology beyond local patches and is consistent with the importance of the spatial distribution and organization of tumor, stromal, and immune cell populations within the tumor microenvironment.

\subsection{Spatial Visualization and Molecular Domain Recovery}

Fig.~\ref{fig:gene_expression_maps} shows predicted and measured spatial expression for selected genes across IDC, COAD, and ccRCC. These maps illustrate how ePathST captures broad spatial patterns in gene expression across tissue regions. For the illustrated IDC GATA3 example, ePathST achieved a PCC of 0.88 , compared with 0.89 for H-Optimus-0.

We used the Leiden algorithm to cluster tissue spots into molecular domains separately for the predicted and ground-truth gene expression data. The Adjusted Rand Index (ARI) was used to measure cluster similarity while accounting for agreement by chance. As shown in Fig.~\ref{fig:leiden_comparison}, ePathST achieved an ARI of 0.66, compared with 0.58 for the patch-only ePathST-E model and 0.69 for H-Optimus-0 teacher. The qualitative results demonstrate that additional multiscale context helps recover spatial molecular organization beyond local morphology alone.

\subsection{Efficiency}

A central objective of ePathST is to reduce the computational burden of pathology foundation models while preserving competitive spatial gene expression prediction performance. We evaluated efficiency in terms of inference compute across representative pathology models.

\begin{figure}[t]
    \centering
    \includegraphics[width=\columnwidth]{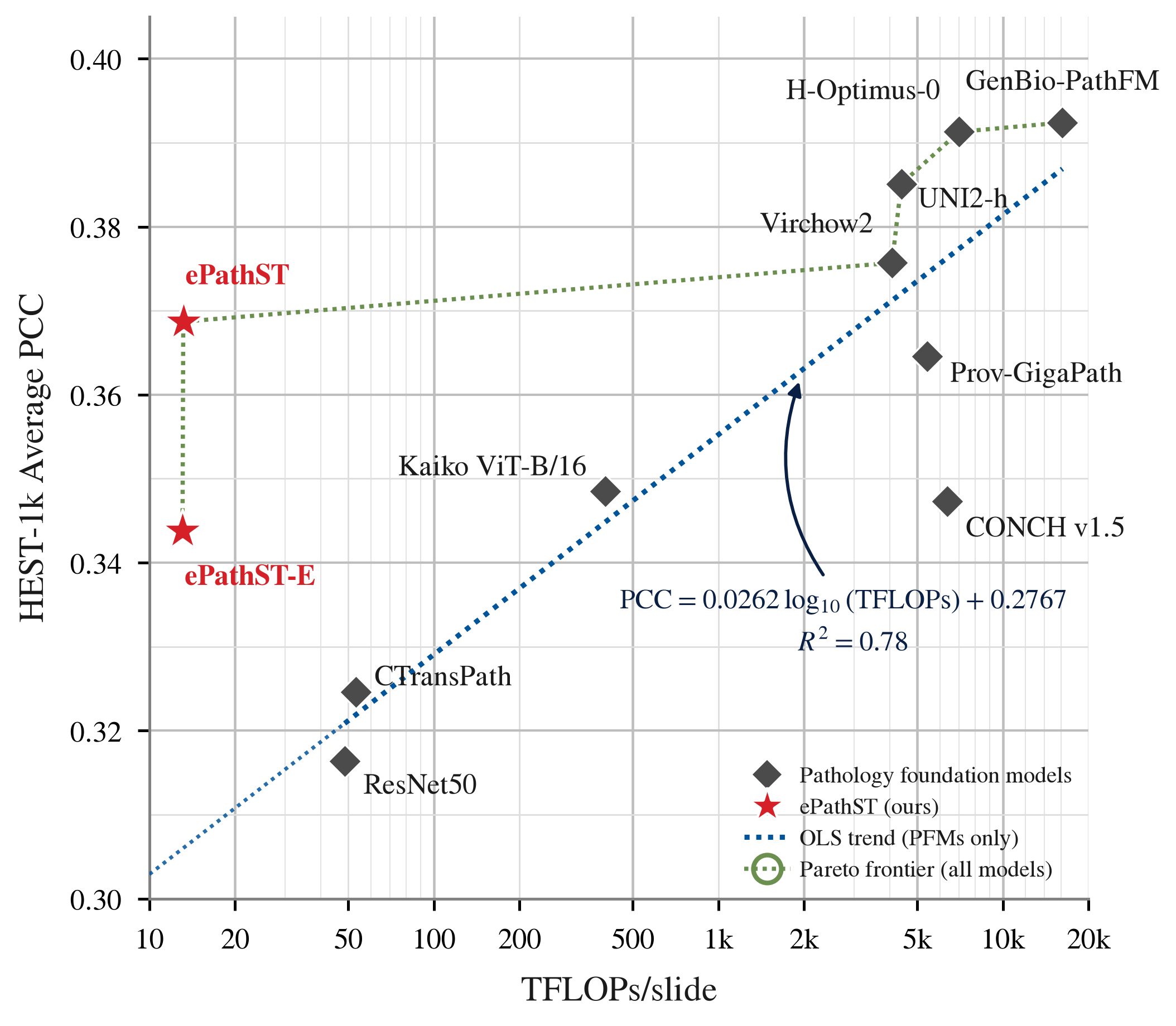}
    \vspace{-10pt}
    \caption{Compute--performance trade-off on HEST-1K.}
    \label{fig:tflops_hest_pareto}
\end{figure}

As shown in Fig.~\ref{fig:tflops_hest_pareto}, ePathST operates in an extremely low-compute regime relative to existing pathology foundation models while maintaining competitive HEST-1K performance. The log-linear Ordinary Least Squares (OLS) regression fitted to prior pathology models,

{\small
\begin{equation}
\mathrm{PCC} = 0.0262\log_{10}\!\left(\mathrm{TFLOPs}\right) +  0.2767, \quad R^2=0.78
\label{eq:ols_compute}
\end{equation}
}
indicates a strong relationship between computational cost and predictive performance among existing models. Existing pathology models generally require substantially greater computational resources to achieve stronger predictive performance. In contrast, ePathST achieves an average PCC of 0.3687 at only 13.15 TFLOPs/WSI, substantially exceeding the OLS-predicted PCC of 0.306 at the same compute level. This demonstrates that ePathST achieves greater predictive efficiency than expected from the prevailing compute--performance trend.

The compute--performance analysis places ePathST on the Pareto frontier, indicating that no evaluated model achieves both higher predictive performance and lower computational cost. As shown in Table~\ref{tab:compute_efficiency}, models such as H-Optimus-0 and GenBio-PathFM achieve somewhat higher PCC but require hundreds to over a thousand times more compute, whereas lower-compute baselines achieve substantially lower PCC. Thus, ePathST establishes a new efficient operating point on the compute--performance frontier.

\begin{table}[t]
\centering
\caption{Compute--performance comparison on HEST-1K. Relative TFLOPs are normalized to ePathST.}
\label{tab:compute_efficiency}

\setlength{\tabcolsep}{7pt}
\footnotesize

\begin{tabular}{lccc}
\toprule
\textbf{Model} &
\textbf{TFLOPs/WSI} &
\textbf{Rel. TFLOPs} &
\textbf{Avg. PCC $\uparrow$} \\
\midrule

ResNet50
& 48.56
& 3.69$\times$
& 0.3164 \\

CTransPath
& 53.30
& 4.05$\times$
& 0.3246 \\

Kaiko ViT-B/16
& 399.53
& 30.38$\times$
& 0.3485 \\

Virchow2
& 4,076.58
& 310.01$\times$
& 0.3757 \\

UNI2-h
& 4,393.78
& 334.13$\times$
& 0.3851 \\

Prov-GigaPath
& 5,408.90
& 411.32$\times$
& 0.3646 \\

CONCH v1.5
& 6,380.90
& 485.24$\times$
& 0.3473 \\

H-Optimus-0
& 7,011.44
& 533.19$\times$
& 0.3913 \\

GenBio-PathFM
& 16,191.64
& 1,231.30$\times$
& \textbf{0.3924} \\

\midrule

\textbf{ePathST-E}
& \textbf{13.07}
& \textbf{0.99$\times$}
& 0.3438 \\

\textbf{ePathST}
& \textbf{13.15}
& \textbf{1.00$\times$}
& 0.3687 \\

\bottomrule
\end{tabular}

\end{table}
\begin{table*}[t]
\centering
\caption{Ablation study of spatial-context components on the HEST-1K
spatial gene expression benchmark. PCC is reported across IDC, COAD,
and ccRCC, with the average calculated across the three cancer cohorts.}
\label{tab:ablation}

\setlength{\tabcolsep}{7pt}
\renewcommand{\arraystretch}{1.08}
\small

\begin{tabular}{lccccc cccc}
\toprule

\textbf{Model Variant}
& \textbf{Morph.}
& \textbf{Local}
& \textbf{Meso}
& \textbf{Macro}
& \textbf{Scale-Aware}
& \textbf{IDC}
& \textbf{COAD}
& \textbf{ccRCC}
& \textbf{Avg. PCC} \\

\midrule

ePathST-E (Patch-Only)
& $\checkmark$
& $\times$
& $\times$
& $\times$
& $\times$
& 0.4890
& 0.3151
& 0.2275
& 0.3438 \\

Local-Only PNA
& $\checkmark$
& $\checkmark$
& $\times$
& $\times$
& $\times$
& 0.5161
& 0.3238
& 0.2316
& 0.3572 \\

Mesoscopic-Only PNA
& $\checkmark$
& $\times$
& $\checkmark$
& $\times$
& $\times$
& 0.5237
& 0.3261
& 0.2328
& 0.3609 \\

Macroscopic-Only PNA
& $\checkmark$
& $\times$
& $\times$
& $\checkmark$
& $\times$
& 0.5194
& 0.3249
& 0.2341
& 0.3595 \\

Multiscale PNA
& $\checkmark$
& $\checkmark$
& $\checkmark$
& $\checkmark$
& $\times$
& 0.5272
& 0.3256
& 0.2337
& 0.3622 \\

\midrule

\textbf{ePathST (Scale-Aware PNA)}
& $\checkmark$
& $\checkmark$
& $\checkmark$
& $\checkmark$
& $\checkmark$
& \textbf{0.5384}
& \textbf{0.3302}
& \textbf{0.2375}
& \textbf{0.3687} \\

\bottomrule
\end{tabular}


\end{table*}

\subsection{Ablation Study}

We ablated spatial context and scale-aware fusion while keeping the frozen
ePathST-E encoder fixed. Local-, mesoscopic-, and macroscopic-only PNA
variants isolate $0$--$150\,\mu$m, $150$--$300\,\mu$m, and
$300$--$600\,\mu$m neighborhoods, respectively; Multiscale PNA combines
all three ranges, while ePathST uses separate scale-specific PNA branches
with learned fusion.

The results in Table~\ref{tab:ablation}, show that every spatial-context variant improved upon the Patch-Only baseline (0.3438 average PCC). Mesoscopic context was the
strongest isolated scale on average (0.3609), while the best scale varied
across cancers, with macroscopic context performing strongest among
single-scale variants for ccRCC. Multiscale PNA increased average PCC to
0.3622, but did not consistently outperform the best isolated scale within
each cohort. In contrast, scale-aware ePathST achieved the highest performance
across IDC, COAD, and ccRCC, reaching an average PCC of 0.3687. This represents
a 0.0249 gain over ePathST-E and a further 0.0065 improvement over conventional
multiscale aggregation.

\begin{figure}[t]
    \centering
    \includegraphics[width=1\columnwidth]{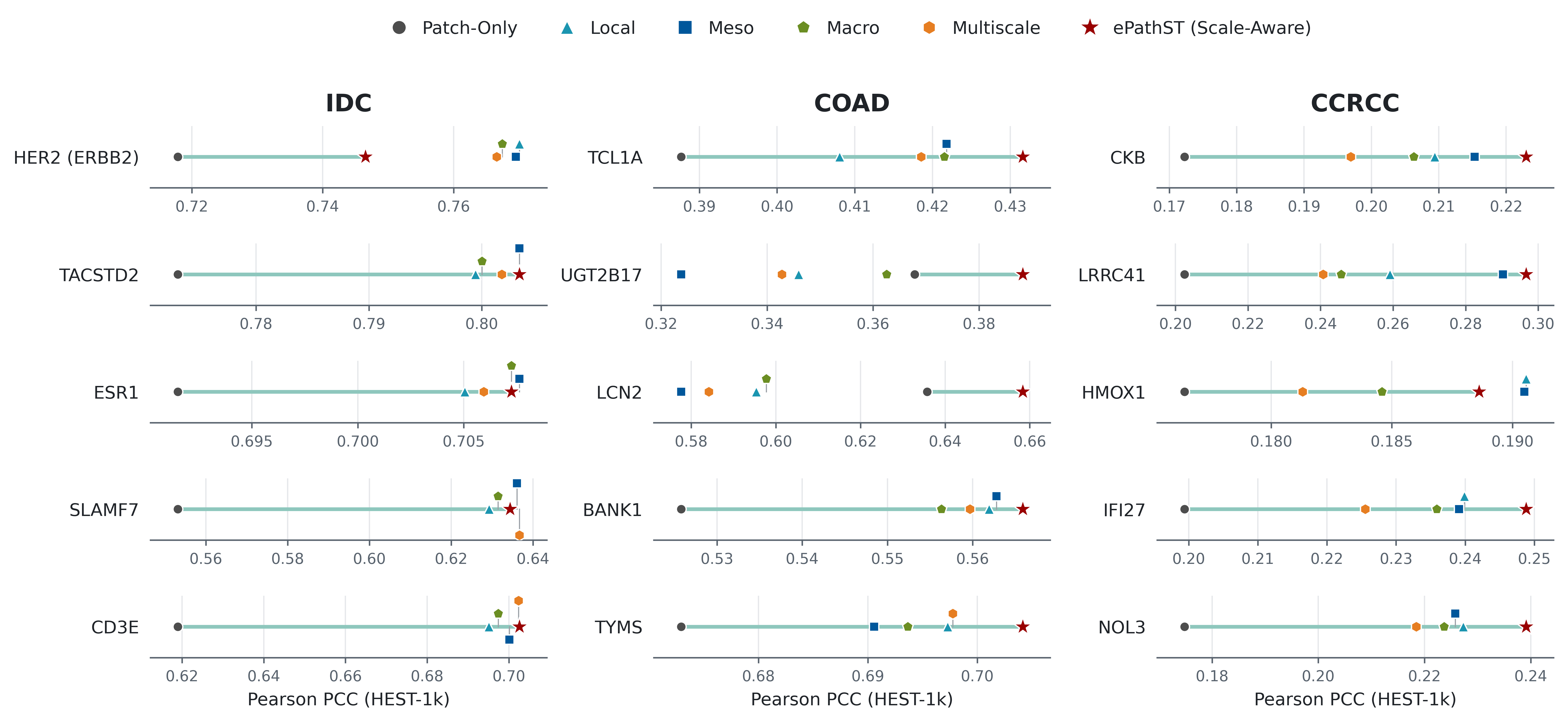}
    \caption{Gene-level PCC across spatial-context ablations for representative
    genes in IDC, COAD, and ccRCC.}
    \label{fig:gene_context}
\end{figure}

Gene-level results in Fig.~\ref{fig:gene_context} further reveal that the optimal spatial scale is target-dependent. For example, ERBB2 (HER2),
a clinically important breast-cancer therapeutic biomarker,
is already strongly predictable from local morphology but benefits from
broader spatial context. In contrast, the immune-associated gene CD3E shows
a much larger gain from contextual modeling, consistent with its dependence
on the surrounding T-cell microenvironment. Similar variation across COAD
and ccRCC suggests that molecular signals are encoded at different physical
scales. Scale-aware fusion therefore provides a unified mechanism for
combining complementary local, mesoscopic, and macroscopic information
rather than imposing a single fixed spatial neighborhood.


\subsection{External Molecular Validation and Survival Analysis}
\begin{figure*}[t]
    \centering
    \includegraphics[width=\textwidth]
    {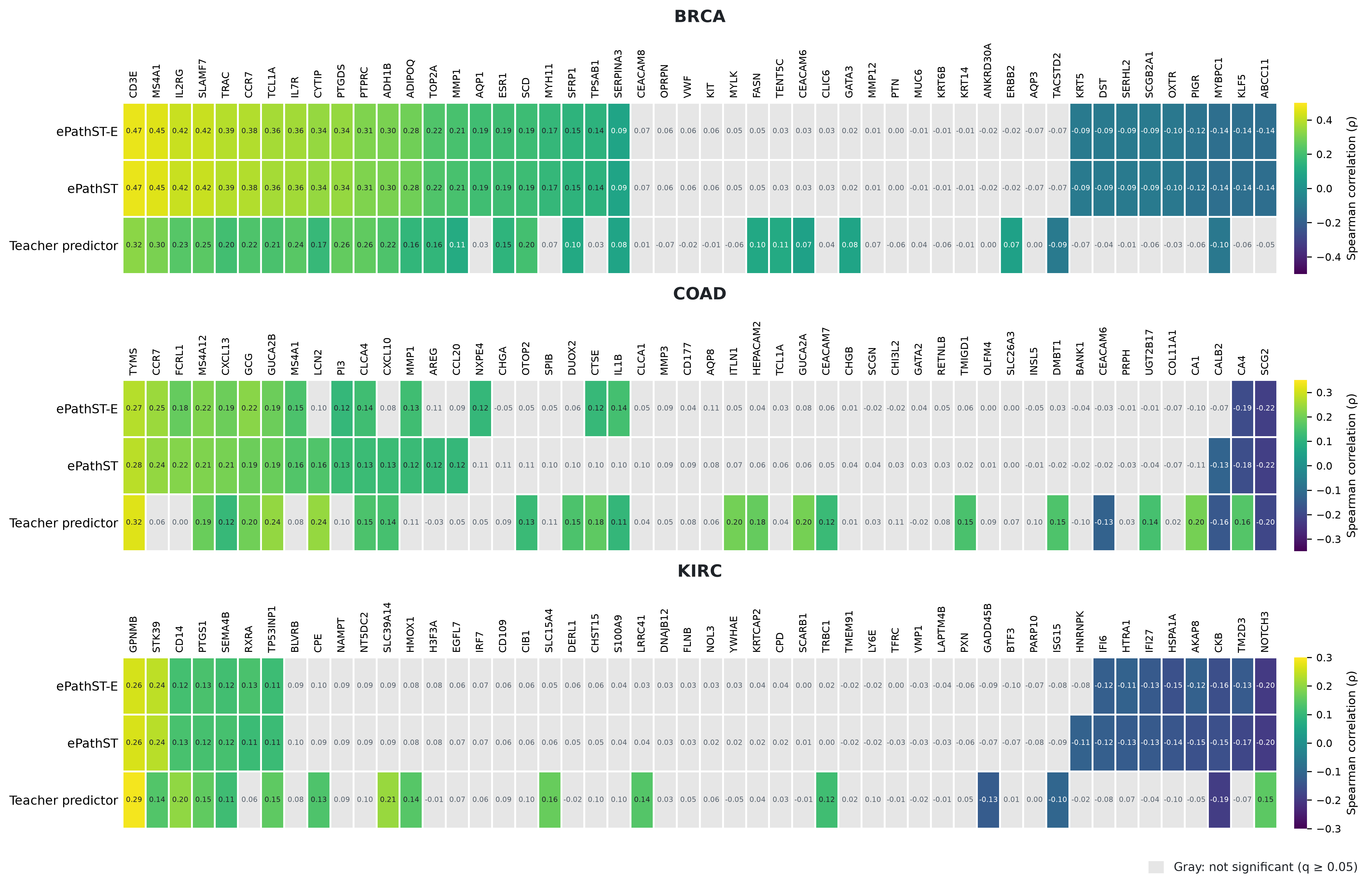}
    \caption{Gene-wise Spearman correlations between predicted
    patient-level expression and matched TCGA bulk RNA.
    Genes are ordered by ePathST correlation within each cancer;
    gray cells indicate BH-adjusted $q\geq0.05$.}
    \label{fig:tcga_molecular}
\end{figure*}

We compared ePathST predictions with bulk RNA at patient-level on TCGA cohorts comprising of 1,030 (BRCA), 413 (COAD), and 488 (KIRC) patients. Median gene Spearman correlations across cancer-specific HVG50 genes were 0.057 for BRCA, 0.083 for COAD, and 0.029 for KIRC. After Benjamini-Hochberg multiple testing corrections, 22 genes for BRCA, 15 for COAD, and 7 for KIRC showed significant positive correlations and 9, 3, and 9 genes showed significant negative correlations ($q<0.05$) respectively. Gene correlations across the three prediction models are shown in Fig.~\ref{fig:tcga_molecular}. Post hoc examples include strong concordance for CD3E and MS4A1 in BRCA ($\rho=0.47$ and $0.45$), TYMS in COAD ($\rho=0.28$), and GPNMB in KIRC ($\rho=0.26$). Purity-adjusted analyses identified either significant positive or negative correlations for 34, 17, and 12 genes, across BRCA, COAD and KIRC. These comparisons assess patient-level molecular concordance rather than spatial prediction accuracy.

\begin{figure}[t]
    \centering
    \includegraphics[width=\columnwidth]
    {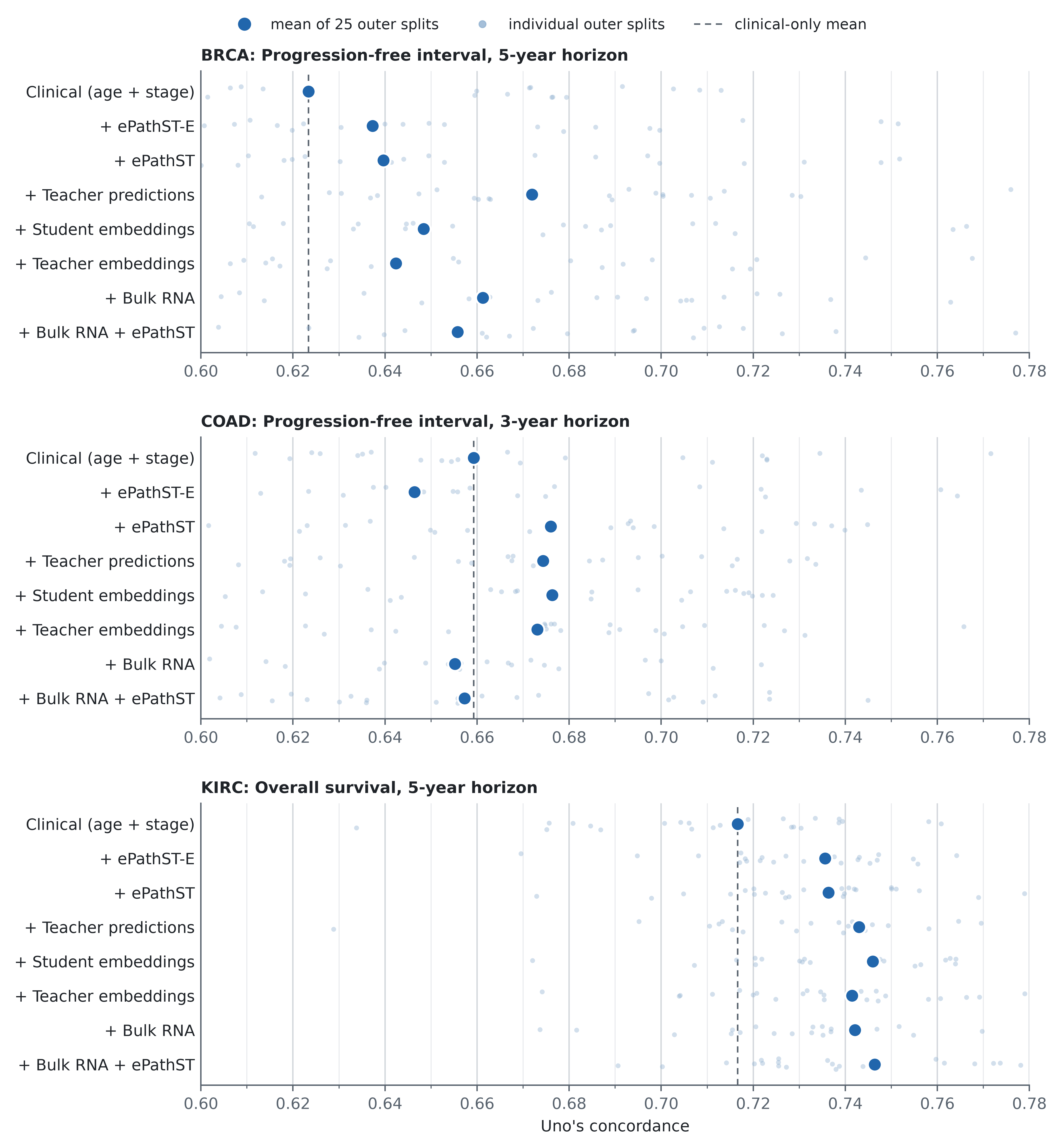}
    \caption{TCGA prognostic discrimination using clinical
covariates alone or with additional features.
Large and small points show mean and individual Uno's C
across 25 outer splits; dashed lines mark clinical-only means.}
    \label{fig:tcga_discrimination}
\end{figure}

As per our prognostic evaluation, our cohort included of 994 BRCA patients with 130 progression
events, 384 COAD patients with 101 progression events, and 483 KIRC
patients with 162 deaths. As shown in Fig.~\ref{fig:tcga_discrimination}, clinical variables are compared with combinations incorporating predicted
expression, measured bulk expression, or image embeddings. Among
25 outer cross-validation splits, ePathST-predicted expressions combined with age and cancer stage, increased mean Uno's concordance by 0.016 in BRCA,
0.017 in COAD, and 0.020 in KIRC.

\begin{figure}[t]
    \centering
    \includegraphics[width=\columnwidth]
    {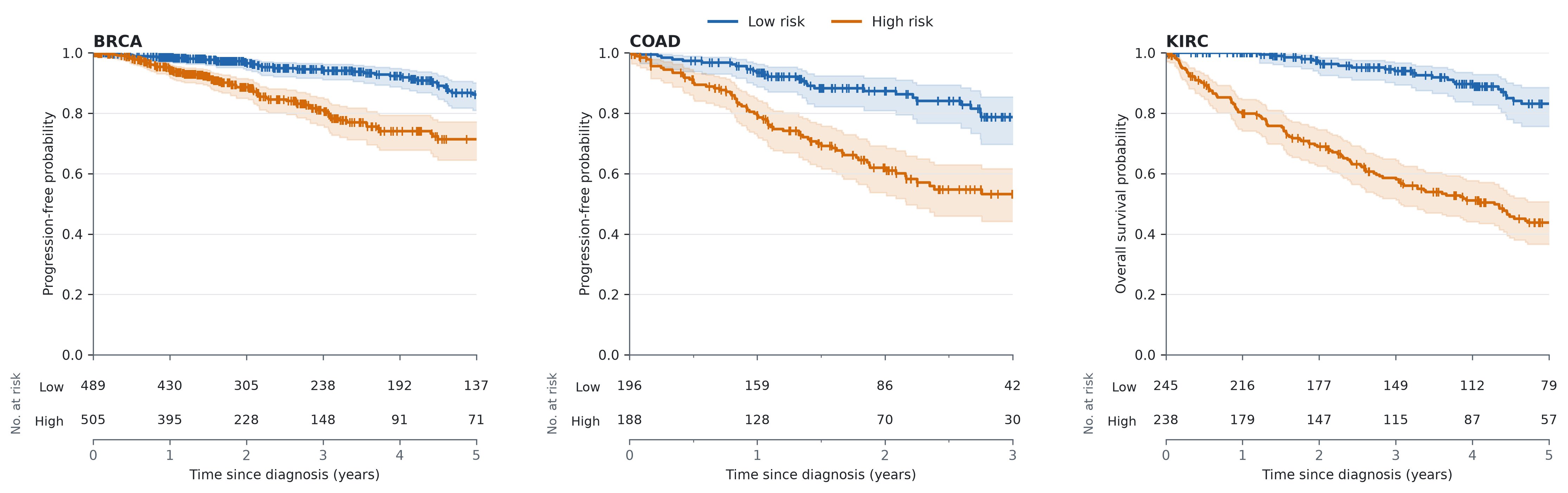}
    \caption{Exploratory Kaplan--Meier curves for low and
high risk groups defined by held out clinical plus ePathST
scores. Shading shows 95\% confidence intervals; ticks
indicate censoring. Numbers at risk appear below.}
    \label{fig:tcga_km}
\end{figure}

We assessed clinically adjusted Cox analyses in associations between
outcomes and the standardized mean of combined clinical and ePathST risk percentiles. The score was associated with COAD progression and KIRC mortality, while the BRCA association was not significant as depicted in (Table~\ref{tab:tcga_cox}). Exploratory Kaplan--Meier
curves showed lower progression-free or overall survival in high-risk
groups defined using held-out combined clinical and ePathST scores from
repeat 0 (Fig.~\ref{fig:tcga_km}). These curves describe
combined-score risk stratification. Incremental discrimination beyond age and stage was evaluated through the paired concordance comparisons.

\begin{table}[t]
\centering
\caption{Age- and stage-adjusted Cox associations in TCGA.
Hazard ratios are per SD increase in the out-of-fold
clinical-plus-ePathST risk score.}
\label{tab:tcga_cox}

\setlength{\tabcolsep}{2.5pt}
\renewcommand{\arraystretch}{1.12}
\footnotesize

\begin{tabular}{llccc}
\toprule
\textbf{Cohort} &
\textbf{Endpoint} &
\shortstack{\textbf{Patients/}\\\textbf{events}} &
\textbf{HR (95\% CI)} &
$\boldsymbol{p}$ \\
\midrule
BRCA & PFI & 994/130 & 1.34 (0.94--1.92) & 0.11 \\
COAD & PFI & 384/101 & 1.60 (1.04--2.45) & 0.031 \\
KIRC & OS  & 483/162 & 2.54 (1.64--3.94) &
$3.1\times10^{-5}$ \\
\bottomrule
\end{tabular}
\end{table}

\section{Discussion}

ePathST integrates local histological features with multiscale spatial context for gene expression prediction. Neighboring patches provide morphological context reflecting the spatial organization of malignant, immune, and stromal populations within the tumor microenvironment.  Spatial scales allow larger contextual gain for CD3E which is consistent with surrounding morphology informing predictions of immune-associated expression. After extreme knowledge distillation, we observed the improved Leiden clustering that supports additional spatial context from multiscale PNA GNN. These findings show that spatial tissue context improves gene expression prediction even though the GNN does not directly establish cellular interactions.

External TCGA validation showed significant correlations between predicted and measured expression for HVG50 genes, including CD3E, MS4A1, and PTPRC in BRCA. CD3E and MS4A1 stayed significant even after adjusting tumor purity. We saw positive correlations in COAD and KIRC too, which further supports molecular concordance across cancer types. However, low median correlations and a few significant negative associations show that concordance still dependent on individual gene. Bulk RNA comparisons are unable to show spatial localization and they make it difficult to separate changes in cell abundance from changes in gene expression within individual cells.

Combined clinical and ePathST risk scores were associated with COAD progression and KIRC mortality, suggesting potential prognostic relevance. The computational efficiency of ePathST supports larger studies of molecular heterogeneity. In our additional experiments, we plan to test more genes, more cancer types and additional spatial transcriptomics platforms. Adding cell-level morphology and adaptive spatial neighborhoods may help explain why context improves prediction. Larger cohorts across diverse populations would be needed to test whether predicted gene expression adds prognostic information beyond age and cancer stage.


\section{Conclusion and Future Work}

In this work, we developed ePathST, a computationally efficient pathology model for histopathology representation learning and spatial gene expression prediction. ePathST distills representations from the billion-parameter H-Optimus-0 into a compact ConvNeXt V2-Atto encoder and combines these representations with a scale-aware PNA graph neural network to incorporate spatial tissue context beyond individual histology patches. Each graph node represents the morphological features of its corresponding H\&E patch, while neighboring nodes provide additional information about surrounding tissue architecture. This enables spatial gene-expression predictions to incorporate broader morphological patterns associated with the spatial organization of malignant, immune, and stromal regions within the tumor microenvironment (TME). Across the HEST-1K breast IDC, colorectal COAD, and kidney ccRCC cohorts, ePathST retained approximately 94\% of the predictive performance of H-Optimus-0 with only 215$\times$ fewer parameters and 533$\times$ less compute per WSI. Further, our ablation studies demonstrate that spatial gene expression prediction improved with additional tissue context across heterogeneous physical scales, with scale-aware fusion achieving the strongest overall performance. External TCGA evaluation demonstrated significant positive molecular concordance for selected transcripts across all three cancers, including immune-associated genes in BRCA. Combined clinical and ePathST risk scores were associated with COAD progression and KIRC mortality, although incremental prognostic discrimination beyond clinical covariates was not established. ePathST establishes a new Pareto-optimal operating point in the low-compute regime, demonstrating that lightweight pathology models can achieve competitive spatial molecular prediction with substantially reduced computational cost.

Future work will focus on extending ePathST to larger gene panels such as HVG1000, additional cancer types, and independent spatial transcriptomics datasets to evaluate cross-platform generalization. ePathST can further improve spatial modeling by incorporating cell-level morphology and adaptive spatial neighborhoods. Validation against matched spatial molecular measurements and independent cell annotations will help determine how cell composition and clustering contribute to predicted expression patterns, while additional outcome cohorts will assess prognostic generalization.

\section{Acknowledgments}

We thank Stony Brook Medicine and Stony Brook University for their research support and access to computational resources. We also gratefully acknowledge the Simons Foundation and the Simons Summer Research Program at Stony Brook University for providing research opportunities, mentorship, and a collaborative environment that contributed to the development of this work.

\end{document}